\documentclass[aps,prl,reprint,superscriptaddress,amsmath,amssymb,longbibliography]{revtex4-2}
\usepackage{graphicx}
\usepackage{bm}
\usepackage[dvipsnames]{xcolor} % Added to support the existing blue revision macro.
\usepackage[colorlinks=true,citecolor=blue,linkcolor=blue,urlcolor=blue]{hyperref}
\def\d{\mathrm{d}}
\def\i{\mathrm{i}}
\def\e{\mathrm{e}}

\begin{document}
\title{Internal Josephson effect in gravitational atoms}
\author{Wen-Yuan Ai}
\email{wenyuanai@sjtu.edu.cn}
\affiliation{State Key Laboratory of Dark Matter Physics, Tsung-Dao Lee Institute and
School of Physics and Astronomy, Shanghai Jiao Tong University, Shanghai 201210, China}
\affiliation{Key Laboratory for Particle Astrophysics and Cosmology (MOE), and
Shanghai Key Laboratory for Particle Physics and Cosmology,
Shanghai Jiao Tong University, Shanghai 201210, China}
\begin{abstract}
The internal Josephson effect describes phase-driven occupation exchange between coupled condensate components. In this Letter, we show that this effect can also arise in astrophysical gravitational atoms. We derive the phase-occupation dynamics for two weakly mixed axion-like fields with equal bare masses and examine the nonlinear evolution driven by attractive self-interactions during superradiant growth for different initial cloud states. The nonlinear Josephson dynamics can modulate both the amplitude and frequency of the gravitational waves emitted by the cloud; spectral sidebands can arise even when amplitude modulation is weak. We also study how the internal dynamics modulates the axion-induced polarization rotation of light emitted within the cloud.
\end{abstract}
\maketitle

\textbf{\textit{Introduction.}}---A rotating black hole can amplify a massive bosonic field through superradiance, forming a cloud with hydrogen-like bound states~\cite{Zeldovich:1971ffh,Press:1972zz,Detweiler:1980uk,Dolan:2007mj,Arvanitaki:2010sy,Brito:2015oca,Baumann:2019eav}. The black hole and its cloud together form a gravitational atom. The cloud's growth, radiation, and response to a binary companion can reveal properties of the underlying particle~\cite{Arvanitaki:2014wva,Brito:2017zvb,Baumann:2018vus,Baumann:2019ztm}. With two interacting scalar species, the cloud acquires an additional dynamical degree of freedom, its field composition. This composition can evolve even when the overall energy-density profile remains nearly unchanged.

We show that this additional degree of freedom can give rise to internal Josephson dynamics, analogous to that in coherently coupled condensates~\cite{Josephson:1962zz,Smerzi:1997wby,Zibold:2010rau}. In the nonrelativistic regime, each real scalar field can be described by a slowly varying complex amplitude after separating out the rapid oscillations. When the two fields are well described by a common spatial wavefunction, weak bilinear mixing induces an occupation current governed by the relative phase between their complex amplitudes~\cite{raghavan1999coherent}. When a difference between their bound-state frequencies dominates the relative-phase evolution, it drives an oscillating occupation current, analogous to the AC Josephson effect. When self-interactions are included, the phase evolution becomes occupation-dependent, allowing nonlinear occupation exchange, self-trapping, and, for suitable initial conditions, an internal instability as the cloud grows through superradiance. Axion-like particles provide a concrete realization of this dynamics. Their approximate shift symmetries protect the small masses relevant for black-hole superradiance, while periodic potentials give rise to nonlinear self-interactions~\cite{Peccei:1977hh,Weinberg:1977ma,Wilczek:1977pj}. In multi-axion theories, mixed potential terms can generate the required bilinear coupling~\cite{Svrcek:2006yi,Arvanitaki:2009fg,Kaplan:2015fuy}.

Previous studies have investigated nonlinear resonant transfer between axion fields in cosmological settings~\cite{Cyncynates:2021xzw,Cyncynates:2022wlq}. Multifield effects have also been studied in black-hole superradiance, including competition between bosonic species through their effects on the black hole's spin~\cite{Neves:2024rju} and particle conversion mediated by cubic interactions~\cite{Zhu:2025enp}. In a binary, companion-driven transitions between spatial orbitals of a single field admit a related occupation and phase description~\cite{Boskovic:2025ixx}, with related work examining self-gravity in the tidal response~\cite{Boskovic:2026eth}. Here we study internal exchange between different fields sharing a spatial profile around an isolated black hole, and connect its dependence on the initial cloud composition to gravitational-wave and electromagnetic signatures.

\textbf{\textit{Model and Josephson dynamics.}}---We illustrate the Josephson dynamics using two axion-like fields with a common decay constant $f$ and potential
\begin{equation}
\begin{split}
V=\mu_0^2f^2\sum_{i=1}^2\left(1-\cos\frac{\phi_i}{f}\right)
+\epsilon\mu_0^2f^2\left(1-\cos\frac{\phi_1+\phi_2}{f}\right),
\end{split}
\label{eq:potential}
\end{equation}
where $0<\epsilon\ll1$ parametrizes the weak mixing. Mixed periodic interactions involving linear combinations of axion fields are familiar in multi-axion constructions, including clockwork models~\cite{Kaplan:2015fuy}. Here we adopt a simple effective two-field realization with the interchange symmetry $\phi_1\leftrightarrow\phi_2$, so that the two fields have equal bare masses. We discuss the effects of small bare mass differences in the End Matter.

Expanding around the minimum $\phi_1=\phi_2=0$, the mass-squared matrix has equal diagonal entries $\mu^2=\mu_0^2(1+\epsilon)$ and off-diagonal entry $g=\epsilon\mu_0^2$. Diagonalizing this matrix gives the symmetric and antisymmetric mass eigenfields $\phi_{\pm}\equiv (\phi_1\pm\phi_2)/\sqrt{2}$, with squared masses $\mu_0^2(1+2\epsilon)$ and $\mu_0^2$, respectively. The leading quartic potential is
\begin{equation}
V_4=-\frac{\mu_0^2}{24f^2}
\left[\phi_1^4+\phi_2^4+\epsilon(\phi_1+\phi_2)^4\right].
\label{eq:quartic}
\end{equation}
The negative quartic terms describe attractive interactions, while the full periodic potential remains bounded from below.

The Klein--Gordon equations are ($i=1,2$)
\begin{equation}
 \Box_g\phi_i+\mu_0^2f\sin\frac{\phi_i}{f}
 +\epsilon\mu_0^2f\sin\frac{\phi_1+\phi_2}{f}=0 .
 \label{eq:KG}
\end{equation}
For weak binding, $\alpha=GM\mu\ll1$, the bound-state frequencies are close to $\mu$. We therefore separate the rapid oscillations by writing $\phi_i=\left(\psi_i\e^{-\i\mu t}+\psi_i^*\e^{\i\mu t}\right)/\sqrt{2\mu}$, where $\psi_i$ varies slowly on the time scale $\mu^{-1}$, and carries the effective condensate phase. Expanding the field equations to cubic order, retaining the terms proportional to $\e^{-\i\mu t}$, and neglecting $\ddot\psi_i$ gives~\cite{Namjoo:2017nia,Braaten:2016kzc,Braaten:2018lmj}
\begin{equation}
 \begin{split}
 \i\dot\psi_i={}&\left[-\frac{\nabla^2}{2\mu}+\mu\Phi_N\right]\psi_i
                  +\frac{\epsilon\mu_0^2}{2\mu}\psi_j\\
 &-\frac{\mu_0^2}{8\mu^2f^2}
 \left[|\psi_i|^2\psi_i+
 \epsilon|\psi_1+\psi_2|^2(\psi_1+\psi_2)\right],
 \end{split}
 \label{eq:GP}
\end{equation}
where $j\ne i$ and $\Phi_N=-GM/r+\Phi_{\rm sg}$. The leading time-averaged mass density is $\rho=\mu\sum_i|\psi_i|^2$, which sources the self-gravity correction to the Newtonian potential, $\nabla^2\Phi_{\rm sg}=4\pi G\rho$.

We project both fields onto a common {\it normalized} bound-state profile $\Psi(\mathbf{x})$ by writing $\psi_i=c_i(t)\Psi(\mathbf{x})\e^{-\i(\bar\omega-\mu)t}$, where $\bar\omega$ is the mean of the two diagonal bound-state frequencies, including any common static gravitational shift. With $N_i=|c_i|^2$ and $N=N_1+N_2$, the leading amplitude equations for $\epsilon\ll1$ are
\begin{subequations}
\label{eq:modes}
\begin{align}
 \i\dot c_1&=-\frac{\Delta E}{2}c_1+Kc_2+UN_1c_1,\\
 \i\dot c_2&=+\frac{\Delta E}{2}c_2+Kc_1+UN_2c_2.
\end{align}
\end{subequations}
Here $\Delta E$ denotes the bound-state frequency of component 2 minus that of component 1 in the absence of mixing and vanishes in the interchange-symmetric model considered here. The linear mixing coefficient $K$ and the self-interaction coefficient $U$ are given by
\begin{align}
\label{eq:couplings}
 K=\frac{\epsilon\mu_0^2}{2\mu},\qquad
 U=-\frac{\mu_0^2}{8\mu^2f^2}\int|\Psi|^4\,\d^3\mathbf{x}.
\end{align}
We introduce the dimensionless interaction parameter $\Lambda\equiv UN/K<0$, where the negative sign follows from the attractive self-interaction. The mode equations~\eqref{eq:modes} follow from $\i\dot c_i=\partial H/\partial c_i^*$, with the projected Hamiltonian including the mixed quartic interaction
\begin{equation}
 \begin{split}
 H={}&\frac{\Delta E}{2}(N_2-N_1)+K(c_1^*c_2+\mathrm{c.c.})\\
 &+\frac{U}{2}
       [N_1^2+N_2^2+\epsilon|c_1+c_2|^4].
 \end{split}
 \label{eq:H}
\end{equation}
At fixed $\Lambda$, the contribution of the mixed quartic interaction to the mode equations is suppressed by $\epsilon$. We therefore neglect it in Eqs.~\eqref{eq:modes} but retain it in the numerical evolution below.

We now write $c_i=\sqrt{N_i}\e^{\i\varphi_i}$ and define the relative phase $\Delta\varphi=\varphi_2-\varphi_1$ and normalized population imbalance $\widehat{\Delta N}=(N_2-N_1)/N$. At fixed $N$, using Eqs.~\eqref{eq:modes}, we obtain the occupation current
\begin{equation}
 J\equiv\dot N_2=-KN\sqrt{1-(\widehat{\Delta N})^2}\sin\Delta\varphi .
 \label{eq:current}
\end{equation}
Combining this current with the difference of the component phase equations gives
\begin{subequations}
\label{eq:junction}
\begin{align}
 \dot{\widehat{\Delta N}}&=-2K\sqrt{1-(\widehat{\Delta N})^2}\sin\Delta\varphi,\\
 \dot{\Delta\varphi}&=-\Delta E-UN\widehat{\Delta N}
 +\frac{2K\widehat{\Delta N}\cos\Delta\varphi}
        {\sqrt{1-(\widehat{\Delta N})^2}} .
\end{align}
\end{subequations}
The sinusoidal dependence in Eq.~\eqref{eq:current} is the Josephson current--phase relation. When the frequency difference $\Delta E$ dominates the relative-phase evolution, it drives an oscillating occupation current with angular frequency approximately equal to $|\Delta E|$, as in the AC Josephson effect (see the End Matter). In our interchange-symmetric model, however, $\Delta E=0$. In the resonant linear limit ($\Delta E=U=0$), a cloud initially occupying field 1 evolves as $c_1/\sqrt N=\cos Kt$ and $c_2/\sqrt N=-\i\sin Kt$, exhibiting ordinary Rabi oscillations. Self-interactions feed back on the current through the term $-UN\widehat{\Delta N}$ in the phase equation. %When a component becomes empty, its phase is undefined, but the complex amplitude equations remain regular.

\textbf{\textit{Superradiant preparation.}}---To specify the initial conditions for Eqs.~\eqref{eq:junction}, we consider the cloud's preparation through superradiance. At small occupation the two mass eigenfields grow independently. In the interchange-symmetric limit, write $c_\pm=(c_1\pm c_2)/\sqrt{2}$, with occupations $N_\pm=|c_\pm|^2$. In the linear limit (neglecting self-interactions), their complex bound-state frequencies $\omega_\pm$ have real parts $\operatorname{Re}\omega_\pm=\bar\omega\pm K$, giving a frequency separation of $2K$. For the $211$ orbital ($n=2$, $\ell=m_\phi=1$), the mass dependence of the growth rate can favor the heavier symmetric mode. However, its bound frequency also lies closer to the superradiant threshold $m_\phi\Omega_H$, where $m_\phi$ is the azimuthal number of the orbital and $\Omega_H$ is the horizon angular velocity, so the growth-rate ordering can reverse near saturation. With occupation growth rates $\Gamma_\pm=2\operatorname{Im}\omega_\pm$, the logarithmic occupation ratio $\ln(N_+/N_-)$ changes during linear growth by $\int_0^t(\Gamma_+-\Gamma_-)\d t'$.

For $M=10M_\odot$, initial spin $a_*=0.9$, $\alpha=0.1$, $f=1.34555\times10^{17}\,\mathrm{GeV}$, and $K/\mu=10^{-7}$, the superradiant growth rates from SuperRad give $(\Gamma_+-\Gamma_-)/\Gamma_-\simeq1.62\times10^{-6}$ initially~\cite{Siemonsen:2022yyf}. Starting with equal seed occupations $N_+(0)=N_-(0)=1$, we neglect self-interactions and follow the superradiant growth of the two mass eigenfields to $|\Lambda|=0.05$, evolving the black-hole mass and spin according to the flux equations given in the End Matter. We find an integrated growth-rate difference of $2.78\times10^{-4}$, corresponding to a symmetric occupation fraction of $0.500070$ in this approximation. For these parameters, the small difference in amplification leaves the occupation ratio largely determined by the seeds.

In the mass eigenfield basis, the internal composition of a cloud can be described by the occupation fraction $p(t)=N_+(t)/N(t)$ and, when both modes are occupied, the relative phase $\vartheta(t)=\arg[c_-(t)/c_+(t)]$. At a given initial occupation $N(0)$, the initial cloud for the phase-occupation evolution is specified by $p_0=p(0)$ and $\vartheta_0=\vartheta(0)$. As a reference ensemble, we take independent complex Gaussian seed amplitudes for the two mass eigenfields, with uniformly distributed phases and equal mean occupations~\cite{Baryakhtar:2020gao,Fu:2026lnd}. In the equal-gain approximation, conditioning on $N(0)$ makes $p_0$ uniform on $[0,1]$, while $\vartheta_0$ remains uniform on $[0,2\pi)$. The mass eigenfield occupations are therefore equal on average but can differ substantially in an individual cloud. We also follow preparations dominated by the symmetric or antisymmetric mass eigenfield, which we refer to as {\it symmetric and antisymmetric clouds}, respectively.

At $\Delta E=0$, fixed $N$, and to leading order in $\epsilon$, Eqs.~\eqref{eq:junction} can be rewritten in terms of $p$ and $\vartheta$ as
\begin{subequations}
\label{eq:mass-basis-junction}
\begin{align}
 &\dot p=UNp(1-p)\sin(2\vartheta),\\
 &\dot\vartheta=2K+UN(1-2p)\cos^2\vartheta,
\end{align}
\end{subequations}
where $\widehat{\Delta N}=-2\sqrt{p(1-p)}\cos\vartheta$. Thus, even at $p=1/2$, the two original fields can have different occupations, depending on the relative phase between the mass eigenfields $\vartheta$.

\textbf{\textit{Stability, instability and self-trapping.}}---At $\Delta E=0$ and to leading order in $\epsilon$, the pure symmetric and antisymmetric clouds both have equal populations of the original fields. Their relative phases $\Delta\varphi$ are $0$ and $\pi$, respectively. For the symmetric cloud, the squared frequency of small internal oscillations is $2K(2K-UN)>0$ for attractive interactions. The symmetric state therefore remains stable within this approximation. The antisymmetric cloud minimizes the internal energy at fixed $N$ for $-2<\Lambda<0$, with squared perturbation frequency $\nu^2=2K(2K+UN)$. The oscillation frequency vanishes at $\Lambda=-2$. For $\Lambda<-2$, the antisymmetric state becomes unstable, and the two new lowest-energy stationary states obey
\begin{equation}
 \widehat{\Delta N}_*=\pm\sqrt{1-4/\Lambda^2},
 \qquad \Delta\varphi=\pi .
 \label{eq:branches}
\end{equation}
The two branches are related by interchanging the fields and have squared small-oscillation frequency $\nu_*^2=K^2(\Lambda^2-4)$. Since $c_1+c_2=0$ in the antisymmetric state, the mixed quartic interaction contributes only at fourth order in perturbations and leaves the linear threshold unchanged. 
%The exactly antisymmetric classical solution remains balanced unless perturbed.

\begin{figure*}[t]
 \includegraphics[width=\textwidth]{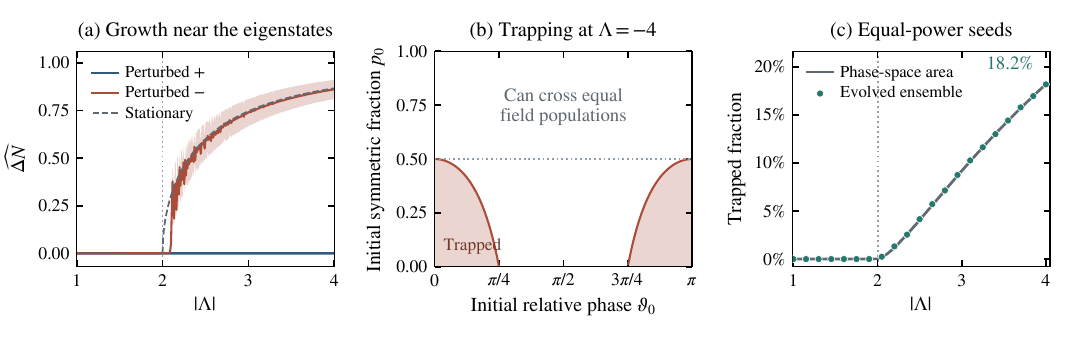}
 \caption{Internal Josephson dynamics and self-trapping. (a) Growth of slightly perturbed symmetric and antisymmetric clouds in the stellar-mass benchmark. The band shows the oscillation range in narrow bins. The dashed curve follows the positive imbalanced stationary branch. (b) The trapped region from Eq.~\eqref{eq:trapping} at fixed $|\Lambda|=4$, in terms of $p_0$ and $\vartheta_0$, with half the phase range shown by symmetry. (c) The trapped fraction for initially uniform $p_0$ and $\vartheta_0$.}
 \label{fig:initial}
\end{figure*}

For a cloud containing both mass eigenfields, the initial occupations and relative phase also determine whether the population imbalance can change sign. At fixed $N$, the Josephson dynamics conserves the shifted energy per quantum $h\equiv H/N-UN/4$. At $\Delta E=0$ and to leading order in $\epsilon$, it reads
\begin{align}
\label{eq:shifted-energy}
 \frac{h}{K}=\sqrt{1-(\widehat{\Delta N})^2}\cos\Delta\varphi
      +\frac{\Lambda}{4}(\widehat{\Delta N})^2 .
\end{align}
Equal field populations ($\widehat{\Delta N}=0$) require $h\geq-K$. At fixed $N$, a trajectory with $h<-K$ therefore stays on one side of equal occupation even though the occupations may continue to oscillate. We refer to this as {\it self-trapping}. In terms of the initial mass eigenfield occupations and relative phase, $h/K=2p_0-1+\Lambda p_0(1-p_0)\cos^2\vartheta_0$. For $0<p_0<1$, the self-trapping condition $h<-K$ therefore reads
\begin{equation}
 (1-p_0)\cos^2\vartheta_0>\frac{2}{|\Lambda|}.
 \label{eq:trapping}
\end{equation}
Figure~\ref{fig:initial}(b) shows the self-trapping region at $\Lambda=-4$. At this value of $\Lambda$, the condition requires $p_0<1/2$, so the antisymmetric mass eigenfield must initially dominate. Occupying only $\phi_1$ corresponds to $p_0=1/2$ and $\vartheta_0=0$, which lies on the self-trapping boundary for the same $\Lambda$.

As superradiance increases $N$, the cloud can cross the instability threshold or enter the self-trapped region. In the benchmark evolution from $\Lambda=-1$ to $-4$, a small perturbation of the antisymmetric state grows after crossing $\Lambda=-2$, while the same perturbation of the symmetric state remains small; see Fig.~\ref{fig:initial}(a). For the reference ensemble with equal gains, the self-trapped fraction reaches $18.2\%$ at $\Lambda=-4$; see Fig.~\ref{fig:initial}(c). The End Matter gives the derivation and the details of the growth calculation.

\textbf{\textit{Validity of the common spatial profile.}}---When $N_1\ne N_2$, the field components experience different local self-interaction potentials. The validity of a common spatial wavefunction $\Psi$ depends on the corresponding matrix elements relative to the energy separations between gravitational bound states. For a hydrogenic $211$ profile, $\int|\Psi|^4\,\d^3\mathbf{x}=3/(1024\pi a^3)$ with $a=(\mu\alpha)^{-1}$. In terms of the binding scale $E_{\rm b}=\mu\alpha^2$ and the cloud mass fraction $f_{\rm cl}=\mu N/M$,
\begin{equation}
 \frac{|U|N}{E_{\rm b}}
 =\frac{\mu_0^2}{\mu^2}\frac{3}{8192\pi}
       \frac{f_{\rm cl}\alpha^2}{Gf^2}.
 \label{eq:spatial}
\end{equation}
For $|\Lambda|=\mathcal O(1)$, this ratio is of order $K/E_{\rm b}$. Weak mixing can therefore realize $|U|N\sim K\ll E_{\rm b}$, with both $K$ and $|U|N$ well below the energy separation between the $211$ and $311$ levels, $5E_{\rm b}/72$. The small ALP quartic coupling and the large spatial extent of the cloud allow this hierarchy at a macroscopic occupation $N\sim K/|U|$. In the benchmark, $|U|N/E_{\rm b}\lesssim4\times10^{-5}$ throughout the evolution to $\Lambda=-4$. The estimated first-order correction to the spatial wavefunction due to the contact self-interaction is $\|\delta\Psi_i\|_2\simeq7.23|U|N_i/E_{\rm b}\lesssim3\times10^{-4}$, as estimated in the End Matter. The benchmark also lies well below $|U|N_i/E_{\rm b}=1/24$, the value at which the local energy minimum disappears in a variational estimate based on rescaling the cloud's spatial extent~\cite{Yoshino:2012kn,Baryakhtar:2020gao,Omiya:2022gwu,Ai:JosephsonCompanion}. Small profile corrections do not imply negligible frequency shifts; binding and self-gravity can still affect the accumulated gravitational-wave phase~\cite{May:2024npn,Takahashi:2026ruw}.

\textbf{\textit{Gravitational-wave~signatures.}}---The spatial components of the stress-energy tensor of the real fields contain terms oscillating near $2\bar\omega$ that source gravitational waves through pair annihilation. For a shared profile, the complex amplitude of the gravitational-wave source is proportional to $NS$, with $S=(c_1^2+c_2^2)/N=(c_+^2+c_-^2)/N$. The source carries azimuthal number $2m_\phi$. The emitted wavelength is shorter than the cloud size, so the radiation must be computed beyond the long-wavelength quadrupole approximation~\cite{Teukolsky:1973ha,Yoshino:2013ofa,Siemonsen:2022yyf}.

The contributions from the two mass eigenfields can interfere according to $|S|^2=1-4p(1-p)\sin^2\vartheta$. Thus, even for identical mass eigenfield occupations, different relative phases can lead to very different instantaneous intensities. In the resonant linear limit ($U=\Delta E=0$), with equal superradiant growth rates and fixed $K$, Eqs.~\eqref{eq:mass-basis-junction} give $p(t)=p_0$ and $\vartheta(t)=\vartheta_0+2Kt$. The normalized intensity factor then evolves as
\begin{equation}
 |S(t)|^2=1-4p_0(1-p_0)\sin^2(\vartheta_0+2Kt).
 \label{eq:linear-beating}
\end{equation}
When both mass eigenfields are occupied, this describes beating between their two annihilation lines, separated by $4K$ in gravitational-wave angular frequency. Self-interactions can change $p$ and make the evolution of $\vartheta$ nonuniform; the depth and timing of the interference minima can therefore vary during growth. The nonlinear evolution of $\arg S$ also affects the gravitational-wave phase. In the original field basis, $|S|^2=1-[1-(\widehat{\Delta N})^2]\sin^2\Delta\varphi=1-(J/NK)^2$, where the last equality follows from the leading-order conservative current in Eq.~\eqref{eq:current}. Since $|S|^2\geq(\widehat{\Delta N})^2$, complete destructive interference is forbidden in the self-trapped region, and a large persistent population imbalance limits the depth of intensity modulation.

Clouds initially close to either the symmetric ($p_0\simeq1$) or antisymmetric ($p_0\simeq0$) mass eigenfield have $|S(0)|^2\simeq1$, but their subsequent evolution can differ substantially. For a purely symmetric cloud, $\widehat{\Delta N}=0$ and $\Delta\varphi=0$, so $|S|^2=1$. Its annihilation frequency $\omega_{\rm GW}=2\bar\omega-\d\arg S/\d t$ is $2\bar\omega+2K+UN$ to leading order in $\epsilon$. The cloud therefore produces a single spectral line at fixed $N$; during superradiant growth, the strain amplitude grows and the frequency drifts, but neither exhibits oscillatory modulation. At fixed $N$, small internal perturbations about this stable state affect both $|S|^2$ and the frequency shift $\omega_{\rm GW}-2\bar\omega$ only at second order in the perturbation amplitude. This quadratic response follows from the invariance of the gravitational-wave source under interchange of the two fields and also applies to perturbations about the balanced antisymmetric state.

\begin{figure*}[t]
 \includegraphics[width=\textwidth]{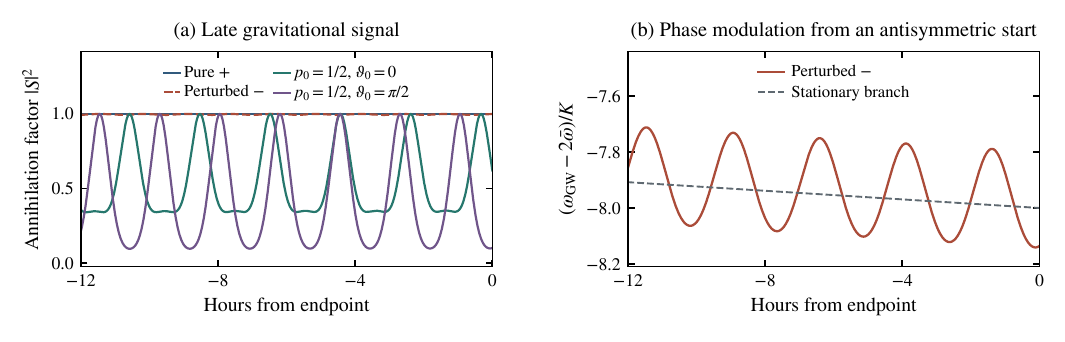}
 \caption{Annihilation radiation during growth in the stellar-mass black-hole benchmark. (a) The normalized annihilation intensity factor $|S|^2$ in the final $12$ hours for different initial mass eigenfield occupation fractions $p_0$ and relative phases $\vartheta_0$. (b) Normalized frequency shift $(\omega_{\rm GW}-2\bar\omega)/K$ of the perturbed antisymmetric cloud over the same interval and the corresponding value on the instantaneous stationary branch.}
 \label{fig:growth}
\end{figure*}

An exactly antisymmetric cloud likewise exhibits no oscillatory modulation; however, its instability at $\Lambda<-2$ amplifies small perturbations, and an initially nearly antisymmetric cloud can subsequently oscillate about an imbalanced stationary branch. Both the balanced antisymmetric state and the imbalanced stationary branches have $\Delta\varphi=\pi$ and hence $J=0$; their normalized intensity factor is therefore $|S|^2=1$. Although the occupations and relative phase are stationary, the phase of $S$ continues to evolve. At fixed $N$ and to leading order in $\epsilon$, the frequency shift $\omega_{\rm GW}-2\bar\omega$ is $-2K+UN$ on the balanced state and $2UN$ on the imbalanced branches. The expressions meet at $\Lambda=-2$, where the slope of this shift with $N$ changes from $U$ to $2U$ at fixed $K$ and $U$. Unlike the balanced states, each imbalanced stationary state breaks the interchange symmetry, allowing a frequency modulation linear in the perturbation amplitude. Let $\omega_{\rm GW,*}=2\bar\omega+2UN$ denote the stationary annihilation frequency on an imbalanced branch. For a small imbalance oscillation $\delta\widehat{\Delta N}=A\cos\nu_*t$ about this branch at fixed $N$, the phase modulation is
\begin{equation}
 \delta\arg S=\operatorname{sgn}(\widehat{\Delta N}_*)A\sin\nu_*t .
 \label{eq:phase-modulation}
\end{equation}
To first order in $A$, the instantaneous frequency is $\omega_{\rm GW}(t)=\omega_{\rm GW,*}+\delta\omega_{\rm GW}(t)$, where $\delta\omega_{\rm GW}(t)=UN\,\widehat{\Delta N}_*\,\delta\widehat{\Delta N}(t)$. The frequency modulation has amplitude $A\nu_*$. By contrast, the intensity factor $|S|^2$ changes only at second order in $A$. In the Fourier spectrum, the central line at $\omega_{\rm GW,*}$ is accompanied by two first-order sidebands at $\omega_{\rm GW,*}\pm\nu_*$; each sideband carries a leading fraction $A^2/4$ of the source power. Josephson dynamics can therefore produce spectral sidebands even when the gravitational-wave intensity modulation is weak.

Figure~\ref{fig:growth}(a) shows pronounced intensity modulation for clouds with $p_0=1/2$, whereas $|S|^2$ remains unity for the purely symmetric cloud and nearly constant for the growing cloud initially close to the antisymmetric state. The latter nevertheless exhibits frequency modulation, as shown in Fig.~\ref{fig:growth}(b).

\textbf{\textit{Polarization rotation.}}---We now consider polarized light emitted within the axion cloud, such as synchrotron radiation from the magnetized accretion flow around the black hole, and study the rotation of its polarization as it propagates out of the cloud. Spontaneous axion decay into photons is negligible for the couplings considered below, while stimulated emission would require a separate treatment of photon escape and plasma effects~\cite{Sen:2018cjt,Spieksma:2023vwl}. The anomalous interaction $-\sum_i g_{i\gamma}\phi_i F_{\mu\nu}\widetilde F^{\mu\nu}/4$, with $g_{i\gamma}=\alpha_{\rm em}C_{i\gamma}/(2\pi f)$, selects the linear combination $g_{1\gamma}c_1+g_{2\gamma}c_2$~\cite{Sikivie:1983ip,Raffelt:1987im}. In the transparent geometric-optics limit, the resulting rotation of the polarization angle is $\delta\chi=\frac12\sum_i g_{i\gamma}[\phi_i({\rm obs})-\phi_i({\rm em})]$~\cite{Carroll:1989vb,Harari:1992ea,Chen:2019fsq}. For an observer sufficiently far from the cloud, $\phi_i({\rm obs})\approx 0$ and the amplitude of the oscillating polarization angle is then $\mathcal A_\chi=|\Psi(\mathbf{x}_{\rm em})||g_{1\gamma}c_1+g_{2\gamma}c_2|/\sqrt{2\mu}$.

For $\Delta E=0$, equal couplings select the symmetric mass eigenfield and give no polarization rotation for a pure antisymmetric cloud. Since $|c_1+c_2|^2=2Np(t)$, Josephson dynamics can modulate $\mathcal A_\chi$ by changing the occupation of the symmetric mass eigenfield. On the imbalanced stationary branches, to leading order in $\epsilon$, we have $|c_1+c_2|^2=N-2K/|U|$. The cancellation of the polarization rotation in the balanced antisymmetric state is thus lifted on the imbalanced branches, while the gravitational-wave intensity factor remains $|S|^2=1$. Equal and opposite couplings select the antisymmetric combination. At nonzero detuning, both choices generally probe both mass eigenfields.

As an illustration, we consider a point emitter in the equatorial plane at $r=6GM$ around a supermassive black hole with $M=4.3\times10^6M_\odot$, taking $\alpha=0.3$, $f=10^{16}\,\mathrm{GeV}$, a cloud mass fraction $f_{\rm cl}=10^{-4}$ and $\Lambda=-3$ at $\Delta E=0$. We hold the cloud occupation fixed and take $C_{1\gamma}=C_{2\gamma}=1$, $p_0=1/2$ and $\vartheta_0=0$. For a steady point emitter observed with $120$ s exposures, the envelope of the polarization rotation varies between $0.67$ and $1.33$ millidegrees as $p(t)$ oscillates. Spatial averaging over the emission region and propagation through the plasma can further modify this estimate~\cite{Chen:2021lvo,Chen:2022oad,Gan:2023swl,Ai:JosephsonCompanion}.

\begin{acknowledgments}
We acknowledge the use of Codex (OpenAI) to help with
writing and running code, exporting figures, and draft
proofreading.
\end{acknowledgments}

\bibliographystyle{apsrev4-2}
\bibliography{Refs}

\clearpage
\section*{End Matter}

\textbf{Superradiant growth and nonlinear evolution.} For $\Delta E=0$, the horizon contribution in the original field basis is~\cite{Detweiler:1980uk,Brito:2015oca} 
$\dot c_i|_{\rm H} =(\Gamma_++\Gamma_-)c_i/4 + (\Gamma_+-\Gamma_-)c_j/4$, with $j\ne i$. The black-hole fluxes are
\begin{subequations}\label{eq:flux}
\begin{align}
 \dot M&=-\sum_{\pm}(\operatorname{Re}\omega_\pm)\Gamma_\pm N_\pm,\\
 \dot J_{\rm BH}&=-m_\phi\sum_{\pm}\Gamma_\pm N_\pm .
\end{align}
\end{subequations}
For nonzero $\Delta E$, the same flux equations apply in the rotated mass eigenfield basis defined below. In the mass eigenfield basis, $\dot c_\pm|_{\rm H}=\Gamma_\pm c_\pm/2$. For cloud preparation, we integrate $\dot N_\pm=\Gamma_\pm N_\pm$ using the SuperRad rates.

For the nonlinear evolution, we solve $\i\dot c_i=\partial H/\partial c_i^*+\i\dot c_i|_{\rm H}$ together with Eqs.~\eqref{eq:flux}, using approximate Kerr growth rates from asymptotic matching and the full quartic interaction in Eq.~\eqref{eq:H}. We update $U$ as the black-hole mass and Bohr radius change. In the stellar benchmark, growth from $\Lambda=-1$ (initial $f_{\rm cl}=1.042\times10^{-3}$) to $-4$ takes $56.8$ days, with an integrated growth-rate difference of $2.2\times10^{-6}$. The nearly symmetric and antisymmetric clouds in Fig.~\ref{fig:initial}(a) start with an imposed imbalance $\widehat{\Delta N}=10^{-6}$. Over this interval, the annihilation loss fraction is below $2\times10^{-8}$. The time integrals of the $322$ occupation growth rates from direct superradiance and the process $211+211\to322+{\rm BH}$ are below $10^{-6}$ and about $0.0025$, respectively. For the latter, $0.0025$ uses the contact-interaction rate with the entire $211$ occupation $N$ assigned to one field~\cite{Baryakhtar:2020gao}. Including self-gravity and black-hole recoil in the single-field rate, with interference between the contact and gravitational amplitudes, raises this estimate to about $0.04$~\cite{Foster:2026nuz}. These estimates assume initially small higher-orbital occupations. Nonlinear corrections to the growth rates and excitation of other orbitals may matter at larger occupations or near saturation~\cite{Ai:JosephsonCompanion}.

\textbf{From superradiant growth to self-trapping.} For $\Delta E=0$ and equal growth rates $\Gamma_+=\Gamma_-=\Gamma$, the common gain term cancels from the equations for $c_i/\sqrt{N(t)}$. The resulting Hamiltonian flow preserves phase-space area and hence the uniform ensemble for a prescribed common $\Lambda(t)$. At fixed $\vartheta$, the instantaneous trapped region in Eq.~\eqref{eq:trapping} spans $0<p<1-2/(|\Lambda|\cos^2\vartheta)$ whenever the upper bound is positive. Integrating the probability measure $\d p\,\d\vartheta/(2\pi)$ over this region gives
\begin{equation}
 {\cal P}_{\rm trap}=\frac{2}{\pi}
 \left[\arccos\sqrt{\frac{2}{|\Lambda|}}
       -\frac{\sqrt{2(|\Lambda|-2)}}{|\Lambda|}\right],
 \label{eq:trapped-area}
\end{equation}
for $|\Lambda|>2$, and zero otherwise, to leading order in $\epsilon$. Evolving $2048$ initially uniform points with unequal gains and the full quartic gives $18.16\%$ at $\Lambda=-4$; see Fig.~\ref{fig:initial}(c). At fixed $K$ and to leading order in $\epsilon$, the equal-gain equations give $\dot h=((\widehat{\Delta N})^2/4)\,\d(UN)/\d t$. During growth, $(\widehat{\Delta N})^2\leq1$ gives $[\d(UN)/\d t]/4\leq\dot h\leq0$. A trajectory that enters $h<-K$ therefore stays there. For $p_0\geq1/2$, the initial energy bound $h(0)\geq-K|\Lambda(0)|/4$ then gives $h(t)\geq-K|\Lambda(t)|/4$, precluding self-trapping up to $|\Lambda|=4$. See Ref.~\cite{Ai:JosephsonCompanion} for other preparations.

\begin{figure*}[t]
 \includegraphics[width=\textwidth]{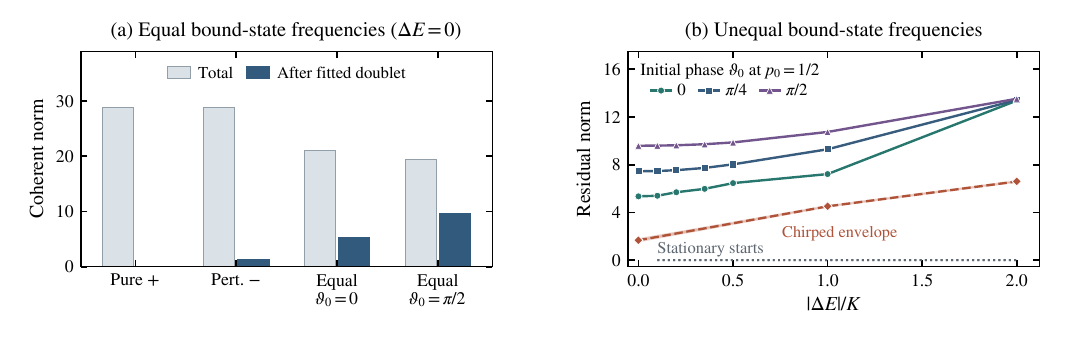}
 \caption{Waveform norms over the final $20$ days for a source at $1\,\mathrm{kpc}$, using the Advanced LIGO design noise curve. (a) Total coherent norms and residual norms after fitting the complex waveform $S(t)$ with a doublet of constant line separation at $\Delta E=0$. (b) Residual norms from the same complex-waveform fit as a function of detuning. The dashed red curve shows the result of fitting only $|S|$ while allowing the line separation to drift linearly in time.}
 \label{fig:waveform-norms}
\end{figure*}

\textbf{Spatial-profile checks.} At fixed $N_i$, the first-order contact-interaction correction to the normalized hydrogenic $211$ profile, neglecting self-gravity, satisfies $\int\Psi^*\delta\Psi_i\,\d^3\mathbf{x}=0$ and
\begin{equation*}
\left[-\frac{\nabla^2}{2\mu}-\frac{GM\mu}{r}+\frac{E_{\rm b}}{8}\right]\delta\Psi_i=\left[\frac{\mu_0^2N_i}{8\mu^2f^2}|\Psi|^2+UN_i\right]\Psi.
\end{equation*}
The $UN_i$ term projects out the source parallel to $\Psi$. For $K$ well below the orbital gaps, the $\ell=1,3$, $m_\phi=1$ response gives the coefficient $7.23$ quoted in the main text. Even with all the occupation in one field, the peak amplitude is below $4.4\times10^{-3}f$ in the stellar benchmark.

\textbf{Detuning and observational signatures.} For $0<|\Delta E|\ll\mu$, write $c_+=\sin\beta\,c_1+\cos\beta\,c_2$ and $c_-=\cos\beta\,c_1-\sin\beta\,c_2$, where $\cos2\beta=\Delta E/\Omega$, $\sin2\beta=2K/\Omega$, and $\Omega=\sqrt{4K^2+(\Delta E)^2}$. We define $p$ and $\vartheta$ in this rotated basis. For $U=0$ and fixed $K,\Delta E$, Eqs.~\eqref{eq:current} and \eqref{eq:junction} give $\d^2(J/N)/\d t^2=-\Omega^2(J/N)$; the same equation holds during growth in the equal-gain approximation. In this limit, a cloud occupying both mass eigenfields emits two gravitational-wave lines separated by $2\Omega$ in angular frequency. For $|\Delta E|\gg K,|U|N$, provided neither original field is nearly empty, $\dot{\Delta\varphi}\simeq-\Delta E$ follows from Eqs.~\eqref{eq:junction}, recovering the AC Josephson limit~\cite{raghavan1999coherent}.

For nonzero $\Delta E$, the shifted energy per quantum in Eq.~\eqref{eq:shifted-energy} generalizes at leading order in $\epsilon$ to
\begin{equation*}
\begin{split}
 \frac{h}{K}=\sqrt{1-(\widehat{\Delta N})^2}\cos\Delta\varphi +\frac{\Lambda}{4}(\widehat{\Delta N})^2
 +\frac{\Delta E}{2K}\widehat{\Delta N}.
\end{split}
\end{equation*}
The last term explicitly breaks interchange symmetry. The lowest-energy stationary state at $\Delta\varphi=\pi$ remains linearly stable as $|\Lambda|$ increases, shifting continuously towards the configuration dominated by the lower-frequency original field. A second local minimum appears when $|\Lambda|>\left[2^{2/3}+(|\Delta E|/K)^{2/3}\right]^{3/2}$. At the threshold, both $\partial h/\partial\widehat{\Delta N}$ and $\partial^2h/\partial(\widehat{\Delta N})^2$ vanish at $\Delta\varphi=\pi$; the minimum emerges with a saddle.

In the stellar benchmark, both mass eigenfields remain superradiant to $|\Lambda|=4$ for $|\Delta E|=K$ and $2K$. To estimate the available occupation, we evolve each eigenfield separately without self-interactions to $\operatorname{Re}\omega_\pm=m_\phi\Omega_H$. At $|\Delta E|=K$, the smaller saturation estimate is $|\Lambda|\simeq46$ for initial spin $a_*=0.9$, compared with $1.70$ for $a_*=0.4$ at otherwise identical parameters. These linear estimates do not predict nonlinear saturation. At $|\Delta E|=K$, a cloud initialized at the lowest-energy minimum follows it with little oscillation, whereas mixed clouds exhibit large occupation exchange. For both detunings, all $192$ sampled initial relative phases at $p_0=1/2$ yield zero crossings of $\widehat{\Delta N}$ during $3.8\leq|\Lambda|\leq4$. 

The phase modulation in Eq.~\eqref{eq:phase-modulation} follows from the leading-order conservative phase relations
\begin{subequations}\label{eq:source-phase}
\begin{align}
 S&=\e^{\i(\varphi_1+\varphi_2)}
 [\cos\Delta\varphi+\i\widehat{\Delta N}\sin\Delta\varphi],\\
 \frac{\d(\varphi_1+\varphi_2)}{\d t}
 &=-UN-\frac{2K\cos\Delta\varphi}
                 {\sqrt{1-(\widehat{\Delta N})^2}} .
\end{align}
\end{subequations}
At fixed $N$, $\dot{\widehat{\Delta N}}=2J/N$ and $|S|^2=1-(J/NK)^2$ at leading order. For the imbalanced branches at $\Delta E=0$, this gives
\begin{equation}
 |S|^2=1-
   \frac{(\widehat{\Delta N}_*)^2}
        {1-(\widehat{\Delta N}_*)^2}
       A^2\sin^2\nu_*t+O(A^3).
 \label{eq:AM}
\end{equation}
This expansion requires $A\ll\min(|\widehat{\Delta N}_*|,1-|\widehat{\Delta N}_*|)$.

For the numerical waveforms, we compute $S(t)$ directly from the complex amplitudes evolved with the full quartic interaction. Including binding and self-gravity, $\bar\omega(t)\simeq\mu[1-\alpha^2(t)/8-(237/1280)f_{\rm cl}(t)\alpha^2(t)]$~\cite{Baryakhtar:2020gao,May:2024npn}; the complex source is proportional to $N(t)S(t)\exp[-2\i\int^t\bar\omega(t')\d t']$. The annihilation power is $P\simeq P_0|S|^2$, with $P_0=(c^5/G)f_{\rm cl}^2\alpha^{14}(0.010929-0.029011\alpha)$ taken from the SuperRad scalar-$211$ saturation calibration at $\alpha\simeq0.1$~\cite{Siemonsen:2022yyf}. The direction- and orientation-averaged strain normalization for one interferometer is $h_{\rm eff,0}^2=8GP_0/[5c^3D^2(2\bar\omega)^2]$ at distance $D$.

After factoring out the common phase due to binding and self-gravity, we fit $S$ with the two-line template $\e^{\i P_5(t)}(b_+\e^{-\i\delta\omega\, t/2}+b_-\e^{\i\delta\omega\, t/2})$, where $P_5$ is a real polynomial of degree at most five, $b_\pm$ are complex constants and $\delta\omega$ is a constant angular-frequency separation fitted up to $30K$. To obtain the squared residual norm, we integrate the squared modulus of the difference between $S$ and the template with weight $h_{\rm eff,0}^2(t)/S_n[\bar\omega(t)/\pi]$ and minimize over the template parameters. Integrating $|S|^2$ with the same weight gives the squared total coherent norm. Here $S_n$ is the one-sided Advanced LIGO design noise power spectral density~\cite{Barsotti:2018aligo}, evaluated at the central gravitational-wave frequency $\bar\omega(t)/\pi$ in the narrow-band approximation. We also fit $|S|$ to the modulus of the template, for which the common phase drops out. In this amplitude-only fit, we replace $\delta\omega\, t$ by $\int^t\delta\omega(t')\d t'$ and allow $\delta\omega(t)$ to vary linearly in time, with both endpoint values bounded by $30K$.

For a source at $1\,\mathrm{kpc}$, the clouds with $p_0=1/2$ and $\vartheta_0=0,\pi/4,\pi/2$ give total coherent norms of $19.4$--$21.1$ and residual norms of $5.35$--$9.59$ over the final $20$ days at $\Delta E=0$. The perturbed antisymmetric cloud maintains $|S|^2>0.9926$ throughout growth and has a total coherent norm of $28.8$ and a residual norm of only $1.36$. At $|\Delta E|=K$, the residual norms are $7.21$--$10.74$ for the mixed clouds and below $0.005$ for clouds initialized on stationary branches. For the amplitude-only fits with linearly drifting separation, the midpoint of the residual range across the three initial phases is about $4.5$ at $|\Delta E|=K$ and $6.6$ at $|\Delta E|=2K$ (Fig.~\ref{fig:waveform-norms}). Larger residuals make deviations from the fitted templates easier to resolve in an ideal observation~\cite{Arvanitaki:2014wva,Isi:2018pzk,DAntonio:2018sff,LIGOScientific:2021rnv}. Testing whether two independently evolving, self-interacting clouds can reproduce the signal requires a fit to their combined waveform.

In the limit $|\Delta E|\gg K,|U|N$, the gravitational-wave and polarization-rotation amplitudes can remain significantly modulated for general initial clouds. However, this arises predominantly from beating between the contributions of the two mass eigenfields instead of occupation exchange.

\end{document}